# A new approach to calculating the cross section of the rainbow scattering of atoms and ions

V. P. Koshcheev[1], Yu. N. Shtanov[2]

1 Moscow Aviation Institute (National Research University), Strela branch, Zhukovsky, Moscow Region, Russia

ORCHID: https://orcid.org/0000-0002-0724-9760, email: koshcheev1@yandex.ru

2 Tyumen Industrial University, branch of Surgut Institute of Oil and Gas, Surgut, Russia

ORCHID: https://orcid.org/0000-0002-5822-3368, email: yuran1987@mail.ru

Abstract: The differential cross section of rainbow scattering is constructed with the potential of interaction between atoms, which is calculated in the first order of Born perturbation theory, taking into account averaging over collective vibrations of atomic electrons and nuclei. This potential energy coincides with the first correction to the total energy of a diatomic molecule, which was previously calculated in the first order of stationary perturbation theory. The differential cross-section of the rainbow scattering of a carbon atom on a carbon atom is zero at zero departure angle and decreases exponentially after reaching the maximum value. The differential cross section of the rainbow scattering of a carbon ion on a carbon atom is not zero at zero departure angle.

The authors of [1] presented the results of an experimental and theoretical study of the rainbow scattering of xenon ions by a single-layer graphene plane. It was noted in [1] that the Ziegler-Biersack-Littmark (ZBL)[2] and Nordlund-Lehtola-Hobler (NLH) [3] potentials do not describe rainbow scattering at zero departure angle for xenon ions from graphene.

The differential cross section of rainbow scattering in the first order of Born perturbation theory has the form [4]

$$\frac{d\sigma}{d\Omega} = \frac{m^2}{4\pi^2\hbar^4}\left|U(\mathrm{q})\right|^2, \tag{1}$$

where $m = \frac{m_1 m_2}{m_1 + m_2}$ is the reduced mass; $d\Omega$ - solid angle element; $q = 2k \sin\theta / 2;$ $\theta$ - scattering angle in the center of mass system; $\frac{\hbar^2 k^2}{2m}$ - kinetic energy of the particle.

The Fourier component of the potential energy of the interaction of two atoms was calculated earlier in the first order of stationary perturbation theory [5,6]

$$U(q) = \frac{4\pi e^2}{q^2} \left[ Z_1 - F_1(q) \right] \left[ Z_2 - F_2(q) \right] \exp\left(-\frac{\mathrm{q}^2 \overline{(\delta \mathrm{r})^2}}{2}\right), \tag{2}$$

where $Z_1 e$ and $Z_2 e$ are the charges of the atomic nuclei.

Atomic form factors $F_1(\mathrm{q})$ and $F_2(\mathrm{q})$ isolated atoms or ions were calculated using atomic wave functions [7], which approximate solutions of the Hartree–Fock equations. . The average square of the amplitude of collective oscillations of electrons and nuclei $\overline{(\delta \mathrm{r})^2} = \overline{(\delta \mathrm{r}_{\mathrm{nucl}})^2} + \overline{(\delta \mathrm{r}_{\mathrm{el}})^2}$ in the vicinity of the minimum potential energy of the interaction of two atoms was calculated by searching for the extremum of the quantum energy of collective oscillations $\hbar\omega$ when solving a system of nonlinear equations

$$\left\{ \begin{array}{c} U(r) = \frac{1}{2\pi^2} \int\limits_0^\infty \mathrm{U(q)} \frac{\sin(qr)}{r} q dq \\ \frac{dU(\mathrm{r})}{dr} = 0 \\ \hbar\omega \approx 2\overline{(\delta \mathrm{r})^2} \frac{d^2 U(\mathrm{r})}{dr^2}. \end{array} \right. \tag{3}$$

If the potential of an isolated atom is approximated by a shielded Coulomb potential

$$\frac{4\pi e}{q^2} \left[ Z_2 - F_2(q) \right] \approx \frac{4\pi Z_2 e}{q^2 + \mu_2^2}, \tag{4}$$

then formula (2) is written as

$$U(q) \approx \frac{4\pi e^2}{q^2 + \mu_2^2} \left[ Z_1 - F_1(q) \right] \exp\left(-\frac{\mathrm{q}^2 \overline{(\delta \mathrm{r})^2}}{2}\right), \tag{5}$$

where $\mu_2^{-1}$ is the length of the shielding potential of an isolated atom (4).

It can be seen $q = \theta = 0$ that the differential cross–section (1) is zero when an atom is scattered on an atom, since $F_1(0) = Z_1$, and when an ion is scattered on an atom, it is not zero, since $F_1^+(0) = Z_1 - 1$.

The wave functions that approximate the solution of the Hartree-Fock equation for isolated carbon atoms and ions and energy $E_i^0$ are presented in [7]. The condition for the applicability of the first-order correction of perturbation theory to the energy of a system in an undisturbed state has the form

$$\left|E^1\right| = \left|\langle U \rangle\right| \ll \left|E^0\right|. \tag{6}$$

The atomic form factor for the carbon atom C(3p) is represented by a solid line, and for the carbon ion C+(2p) - by a dotted line in Fig.1.

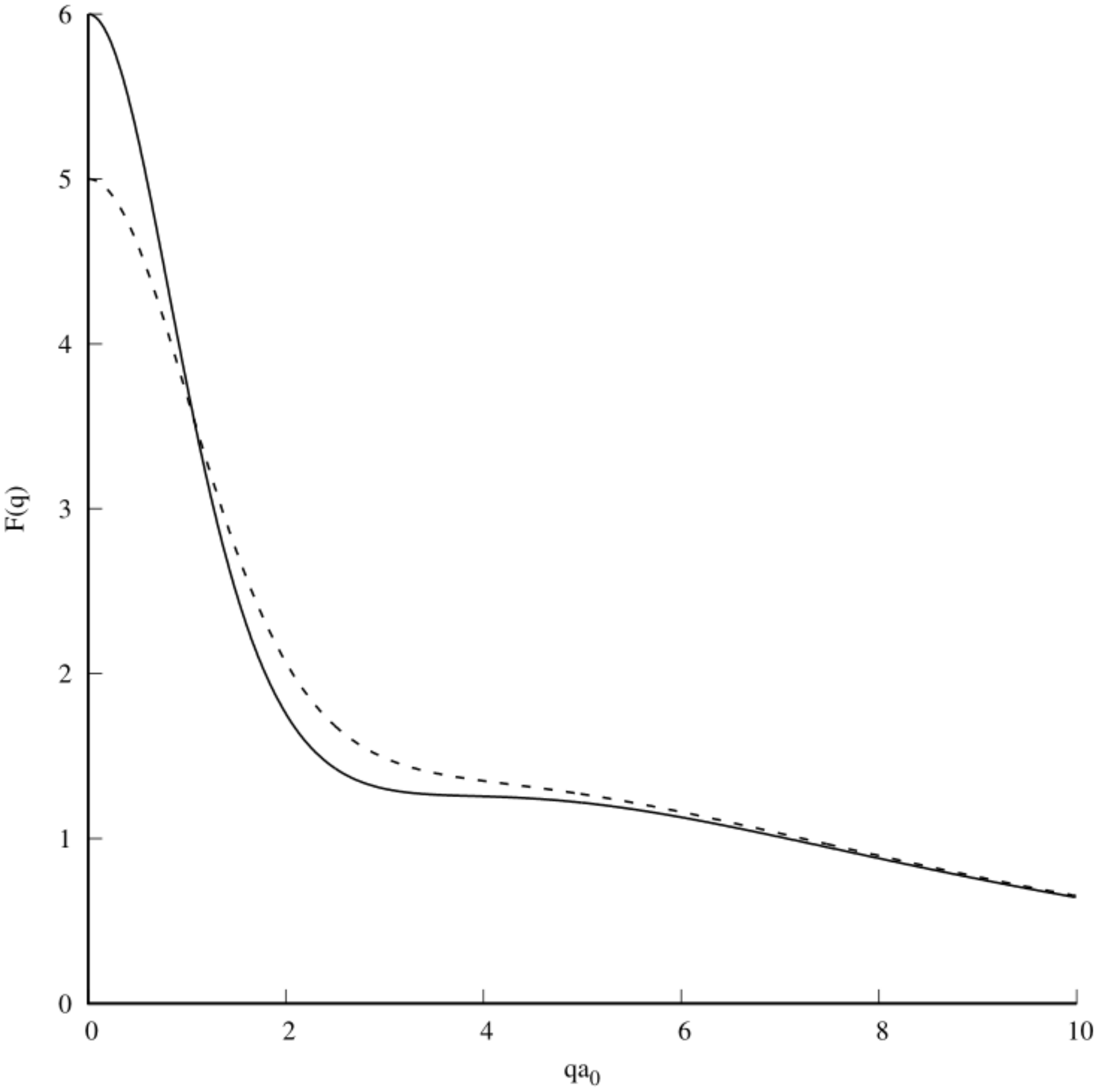

Fig.1.

Numerical solution of the system of equations (3) for determining the dependence of the quantum of energy of collective oscillations on the minimum potential energy for two carbon atoms C(3p)+C(3p) is a solid line, and the carbon atom and ion C+(2p)+C(3p) is a dotted line. in Fig.2.

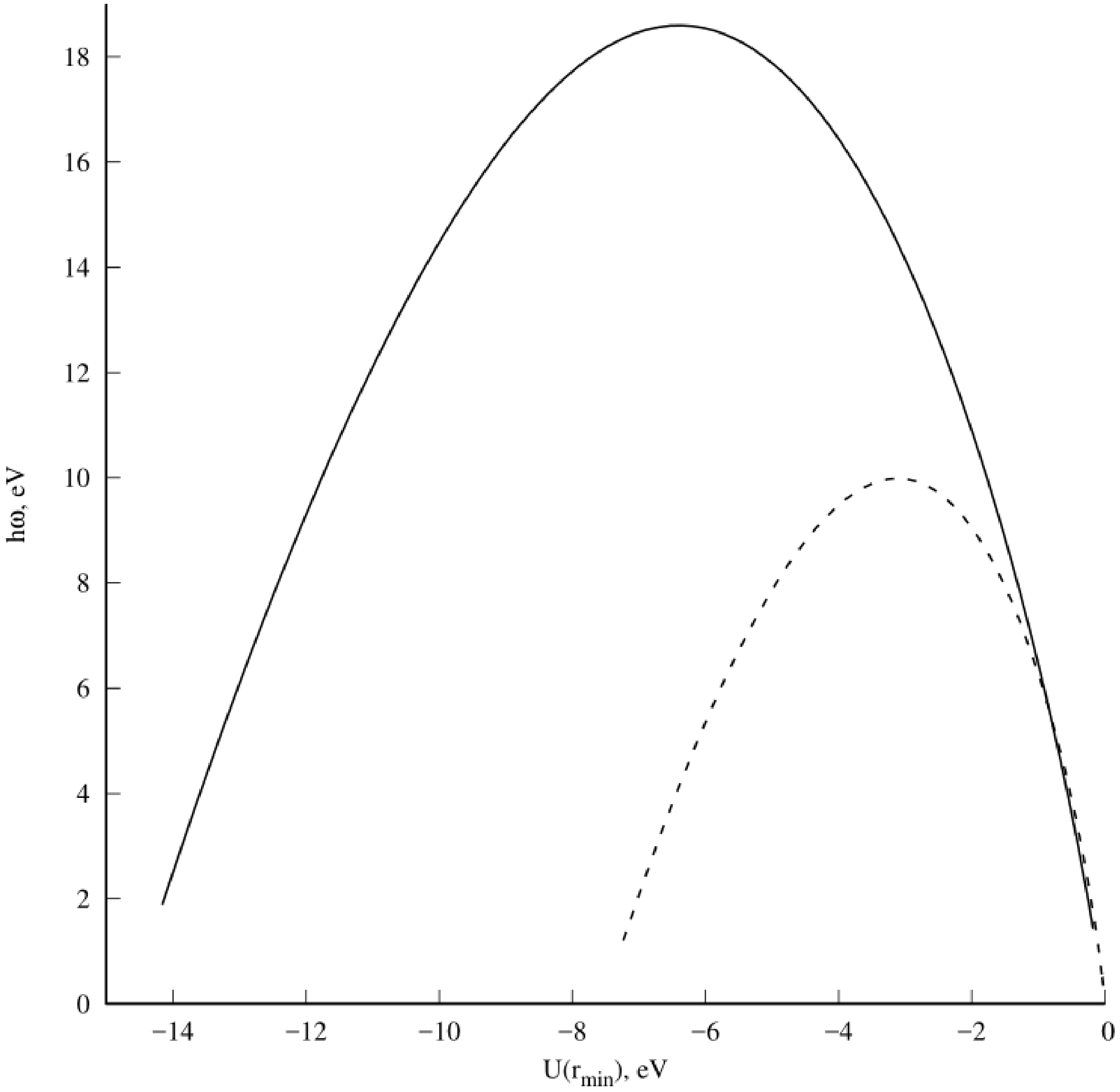

Fig. 2.

Figure 3 shows the total energy for two carbon atoms C(3p)+C(3p) - a solid line and carbon atoms and ions C+(2p)+C(3p) – a dotted line depending on the distance between them.

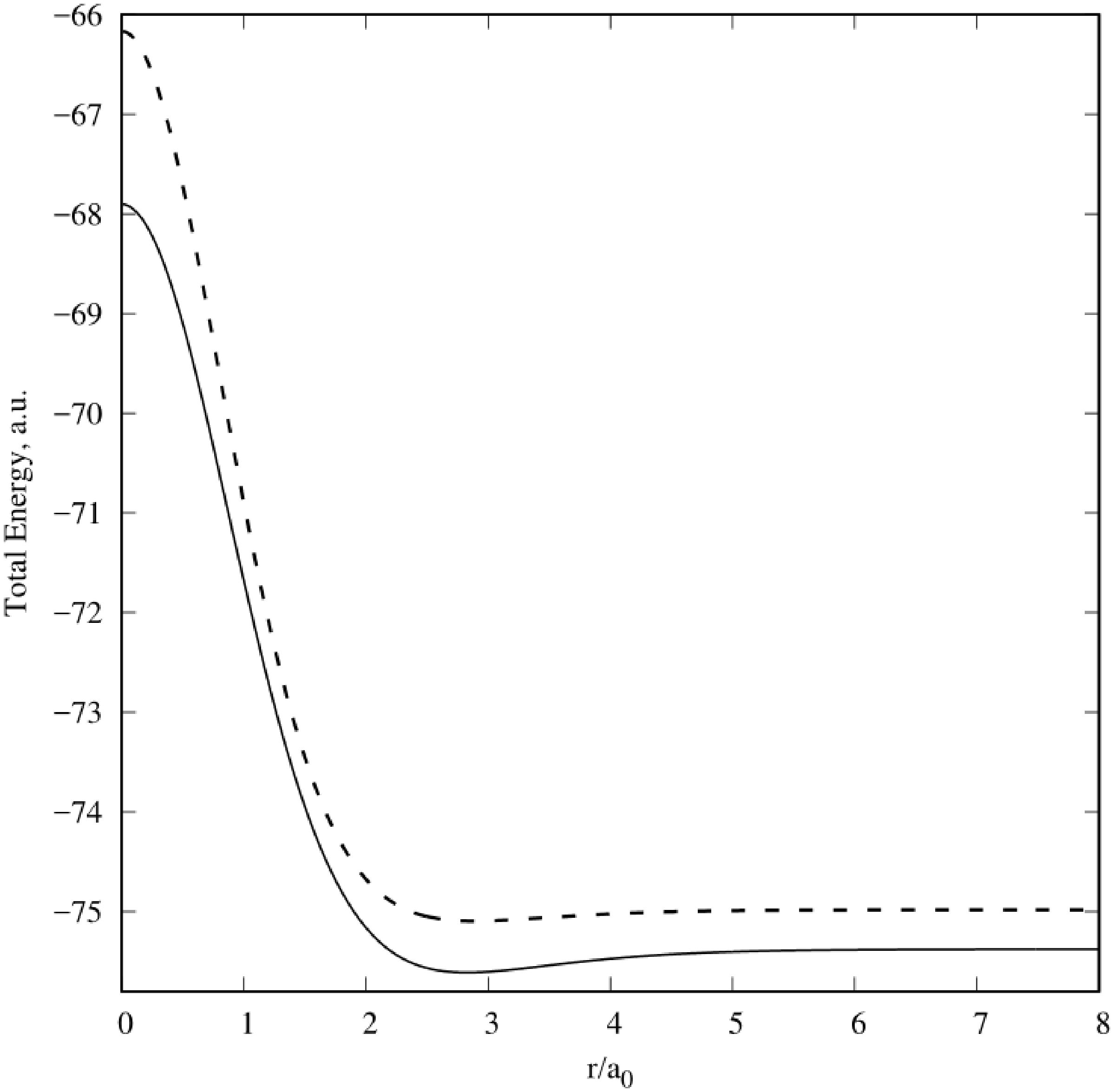

Rice.3.

Figure 4 shows the dependence of the differential cross section of the rainbow scattering on the transmitted wave vector q for two carbon atoms C(3p)+C(3p) - a solid line and carbon atoms and ions C+(2p)+C(3p) – a dotted line.

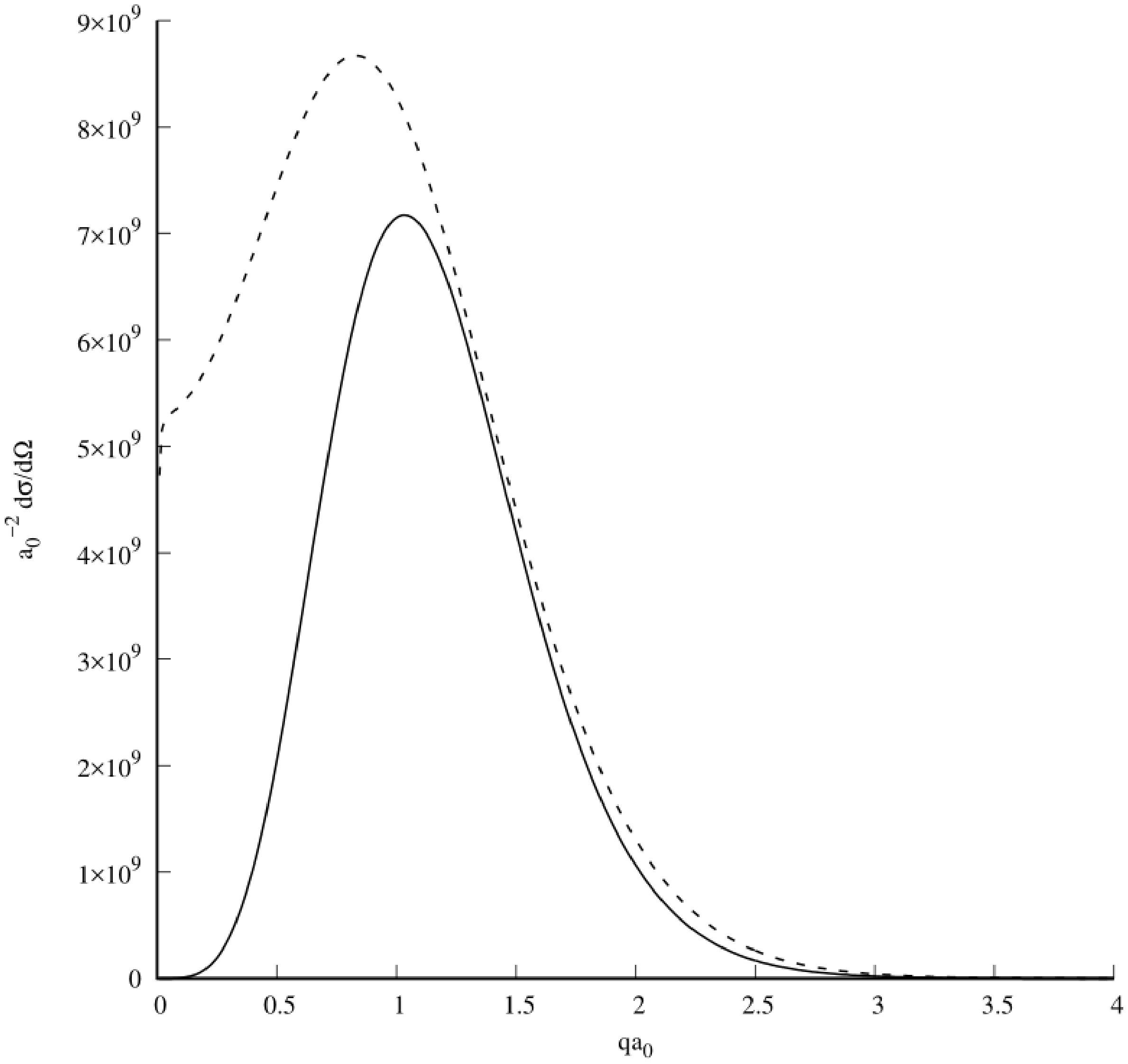

Fig.4.

Additional materials to the article are available in [8].

## Conflict of interest

The authors declare that they have no conflict of interest.

## List of literature